\PassOptionsToPackage{unicode}{hyperref}
\PassOptionsToPackage{hyphens}{url}
\PassOptionsToPackage{dvipsnames,svgnames,x11names}{xcolor}
\documentclass[
]{article}
\usepackage{amsmath,amssymb}
\usepackage{lmodern}
\usepackage{iftex}
\ifPDFTeX
  \usepackage[T1]{fontenc}
  \usepackage[utf8]{inputenc}
  \usepackage{textcomp} 
\else 
  \usepackage{unicode-math}
  \defaultfontfeatures{Scale=MatchLowercase}
  \defaultfontfeatures[\rmfamily]{Ligatures=TeX,Scale=1}
\fi
\IfFileExists{upquote.sty}{\usepackage{upquote}}{}
\IfFileExists{microtype.sty}{
  \usepackage[]{microtype}
  \UseMicrotypeSet[protrusion]{basicmath} 
}{}
\makeatletter
\@ifundefined{KOMAClassName}{
  \IfFileExists{parskip.sty}{%
    \usepackage{parskip}
  }{
    \setlength{\parindent}{0pt}
    \setlength{\parskip}{6pt plus 2pt minus 1pt}}
}{
  \KOMAoptions{parskip=half}}
\makeatother
\usepackage{xcolor}
\usepackage{graphicx}
\makeatletter
\def\maxwidth{\ifdim\Gin@nat@width>\linewidth\linewidth\else\Gin@nat@width\fi}
\def\maxheight{\ifdim\Gin@nat@height>\textheight\textheight\else\Gin@nat@height\fi}
\makeatother
\setkeys{Gin}{width=\maxwidth,height=\maxheight,keepaspectratio}
\makeatletter
\def\fps@figure{htbp}
\makeatother
\NewDocumentCommand\citeproctext{}{}
\NewDocumentCommand\citeproc{mm}{%
  \begingroup\def\citeproctext{#2}\cite{#1}\endgroup}
\makeatletter
 \let\@cite@ofmt\@firstofone
 \def\@biblabel#1{}
 \def\@cite#1#2{{#1\if@tempswa , #2\fi}}
\makeatother
\newlength{\cslhangindent}
\newlength{\csllabelwidth}
\newenvironment{CSLReferences}[2] 
 {\begin{list}{}{%
  \setlength{\itemindent}{0pt}
  \setlength{\leftmargin}{0pt}
  \setlength{\parsep}{0pt}
  \ifodd #1
   \setlength{\leftmargin}{\cslhangindent}
   \setlength{\itemindent}{-1\cslhangindent}
  \fi
  \setlength{\itemsep}{#2\baselineskip}}}
 {\end{list}}
\usepackage{calc}

\ifLuaTeX
\usepackage[bidi=basic]{babel}
\else
\usepackage[bidi=default]{babel}
\fi
\babelprovide[main,import]{american}

\def\languageshorthands#1{}
\providecommand{\pandocbounded}[1]{#1}
\ifLuaTeX
  \usepackage{selnolig}  
\fi
\IfFileExists{bookmark.sty}{\usepackage{bookmark}}{\usepackage{hyperref}}
\IfFileExists{xurl.sty}{\usepackage{xurl}}{} 
\hypersetup{
  pdftitle={vortrace: Fast and Exact Projections through Voronoi
Meshes},
  pdfauthor={Angus Beane, Matthew C. Smith},
  pdflang={en-US},
  colorlinks=true,
  linkcolor={Maroon},
  filecolor={Maroon},
  citecolor={Blue},
  urlcolor={Blue},
  pdfcreator={LaTeX via pandoc}}

\title{\texttt{vortrace}: Fast and Exact Projections through Voronoi
Meshes}

\definecolor{c53baa1}{RGB}{83,186,161}
\definecolor{c202826}{RGB}{32,40,38}

\usepackage[affil-it]{authblk}
\usepackage{orcidlink}
\author[1%
  ]{Angus Beane%
    \,\orcidlink{0000-0002-8658-1453}\,%
    }
\author[2%
  ]{Matthew C. Smith%
    \,\orcidlink{0000-0002-9849-877X}\,%
    }

\affil[1]{New York University, United States%
  }
\affil[2]{Max-Planck-Institut für Astrophysik, Germany%
  }
\date{16 November 2026}

\begin{document}
\maketitle

\section{Summary}\label{summary}

It is common to use a Voronoi mesh to represent a continuous
distribution, for example in astrophysical fluid simulations. This
approach has several attractive properties, such as the ability for the
mesh to smoothly adapt its resolution and for the mesh to move with the
fluid's bulk velocity. However, compared to a structured, regular mesh,
Voronoi meshes are a more complicated data structure to represent and
manipulate, integrating through them is more cumbersome, and an explicit
mesh construction is computationally and memory intensive.
\texttt{vortrace} is a Python package for performing fast and exact
integrals through Voronoi meshes. It makes the minimum number of nearest
neighbor searches possible and does not perform a costly mesh
construction. Its intended use case is for post-processing simulation
output from codes that use Voronoi mesh representations, such as the
magnetohydrodynamics code \texttt{AREPO} (\citeproc{ref-AREPO}{Springel,
2010}). Other codes which use or support Voronoi mesh representations
include \texttt{TESS} (\citeproc{ref-Duffell2011}{Duffell \& MacFadyen,
2011}), \texttt{FVMHD3D} (\citeproc{ref-Gaburov2012}{Gaburov et al.,
2012}), \texttt{SHADOWFAX}
(\citeproc{ref-Vandenbroucke2016}{Vandenbroucke \& De Rijcke, 2016}),
\texttt{ChaNGa} (\citeproc{ref-Chang2017}{Chang et al., 2017}), and
\texttt{CMACIONIZE} (\citeproc{ref-Vandenbroucke2018}{Vandenbroucke \&
Wood, 2018}). Compared to codes which make projections by first
explicitly constructing the mesh, \texttt{vortrace} is between 6 and 12
times faster and uses between 5 and 18 times less memory.

\section{Statement of need}\label{statement-of-need}

Nearly all systems in astrophysics are observed in projection, and so
efficient methods for taking projections of astrophysical simulations is
essential. The ease of this projection is directly impacted by the
choice for discretizing the continuous fluid distribution. For example,
in a Cartesian or adaptive mesh one can geometrically select the cells
that intersect a ray and determine their intersection widths. Or in
smoothed particle hydrodynamics, one can efficiently select the gas
particles where the ray intersects their smoothing kernel.

However, for approaches that rely on an unstructured Voronoi mesh, these
projections are significantly more complicated. It is not obvious which
cells intersect a ray and what their intersection widths are. If the
Voronoi mesh is available, then the integral can be done exactly. But
the mesh construction can be a costly operation, and navigating Voronoi
mesh data structures adds algorithmic complexity. If the Voronoi mesh is
not available, then one can attempt to sample points along the ray,
determine the value of the field at each point, and take a sum. However,
because one does not know \emph{a priori} where the intersections are,
and because a cell along the ray might be very small but nonetheless
very dense, it is necessary to grossly oversample the ray to get an
exact result.

\texttt{vortrace} solves the issues with both of these prior methods by
segmenting the ray at exactly the faces of each cell. It does this by
using the properties of the Voronoi mesh without relying on an explicit
mesh construction. This allows \texttt{vortrace} to make the fewest
number of nearest neighbor searches possible, and gives the exact
integral even if the ray intersects tiny cells.

\section{State of the field}\label{state-of-the-field}

Many tools exist for this common operation of projections through
astrophysical fluids. We focus here specifically on their treatment of
unstructured Voronoi meshes.

Many packages simply treat the Voronoi mesh as if it were an SPH
simulation, taking the smoothing length of each particle to be a
constant multiple of the cell size. This is done in, e.g., \texttt{yt}
(\citeproc{ref-yt}{Turk et al., 2011}) and \texttt{gadgetviewer}
(\citeproc{ref-gadgetviewer}{Helly, 2025}). These codes have an
advantage of being efficient and easy to use, and \texttt{yt} integrates
naturally into Python-based workflows. However, the computed projections
are not exact and will overly smooth the integral, especially in dense
regions.

\begin{figure}
\centering
\pandocbounded{\includegraphics[keepaspectratio]{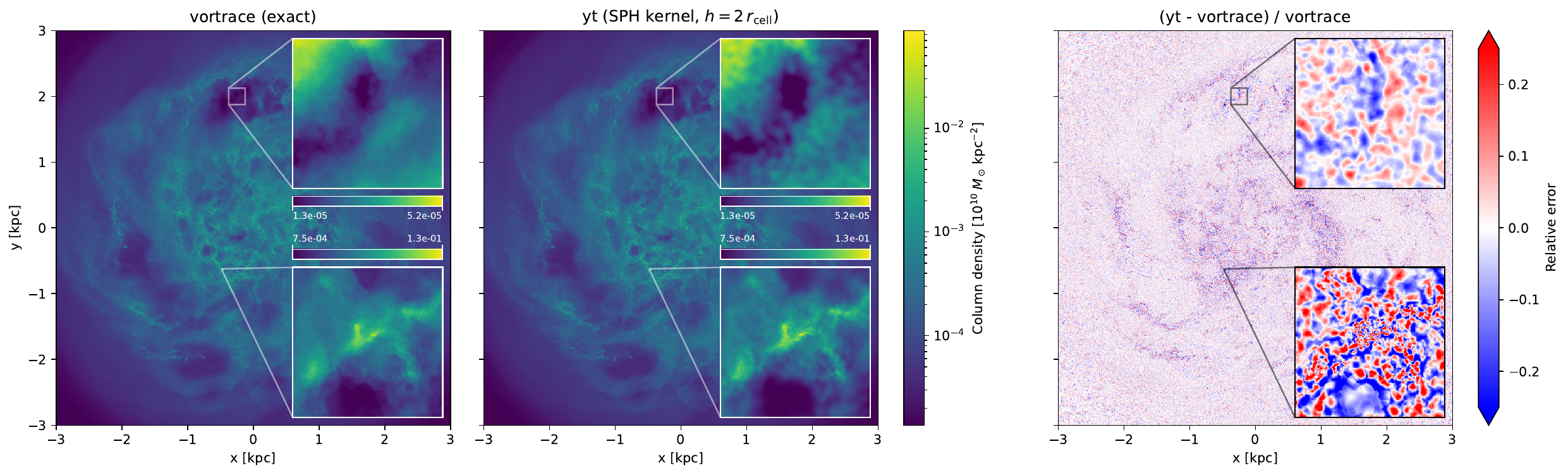}}
\caption{Column density through a 4 kpc slab of an isolated dwarf-galaxy
simulation. The mass resolution is \(2.5\,M_{\odot}\) and cells vary in
size from 1 to 7 pc in the disk. The main image has side length of
\(6\,\text{kpc}\) with \(1024^2\) pixels. The left panel shows the exact
computation with \texttt{vortrace} and the middle panel shows the
SPH-kernel calculation with \texttt{yt}. We use the default smoothing
length of \(h=2\,r_\mathrm{cell}\). The right panel shows the relative
difference between the two. Each panel has two insets, a 250~pc window
on an underdense region (upper) and a 15~pc window on a dense region
(lower). Each inset has a separate \(256^2\) grid and its own colorbar
in the left and middle panels. The scripts that produce this figure are
included in the repository
(\texttt{paper/yt\_comparison/}).\label{fig:yt}}
\end{figure}

We demonstrate this in \autoref{fig:yt}, showing a projection through an
isolated dwarf-galaxy simulation from (\citeproc{ref-Smith2026}{M. C.
Smith, 2026}), with a mass resolution of \(2.5\,M_{\odot}\) at
\(t\sim800\,\text{Myr}\). The left and middle panels show the exact
(\texttt{vortrace}) and SPH (\texttt{yt}) projections. Insets for an
underdense region and a dense region are shown with sizes of 250~pc and
15~pc respectively. These insets have their own color bars to better
show the difference between the two projections. It is clear from the
visible edges in the insets that the \texttt{vortrace} projection more
faithfully represents the underlying Voronoi mesh, while the \texttt{yt}
projection smooths this small-scale structure. This is shown
quantitatively in the right panel, where errors in the insets are
typically on the order of \(10\text{--}20\%\).

\begin{figure}
\centering
\includegraphics[width=0.7\linewidth,height=\textheight,keepaspectratio]{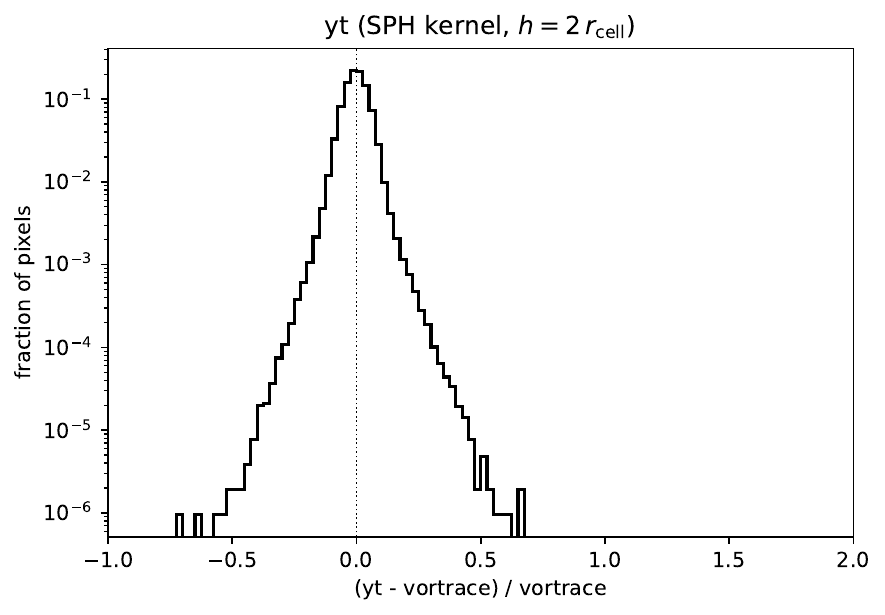}
\caption{Distribution of the per-pixel relative error of the SPH-kernel
treatment, \((\mathrm{yt} - \mathrm{vortrace}) / \mathrm{vortrace}\),
for the projection of \autoref{fig:yt}.\label{fig:hist}}
\end{figure}

For the projection in \autoref{fig:yt}, we further show the distribution
of errors for all pixels in \autoref{fig:hist}. The distribution is
roughly symmetric with \(10\%\) of pixels having errors greater than
\(\sim7\%\).

On a single thread, \texttt{yt} takes 21.3~s compared to 281.3~s for
\texttt{vortrace}.\footnote{These numbers exclude building the particle
  bitmap index of \texttt{yt} and the kD-tree of \texttt{vortrace}. Both
  are single-threaded and take 18.6 and 13.3~s, respectively. Also note
  that we set the \texttt{yt} chunk size to 0, meaning that each
  snapshot file is a chunk.} However, \texttt{vortrace} parallelizes
more efficiently -- on 32 cores, the timings are 14.4~s compared to
19.2~s for \texttt{yt} and \texttt{vortrace}, respectively. For quick
visualization purposes, the accuracy difference between the two is not
so important, and so an SPH approach as in \texttt{yt} may be preferred.
However, for use cases where accuracy is important, especially in the
tails of the integrated distribution, then taking the exact projection
would be preferred.

Other packages compute the exact result by constructing the Voronoi
mesh, either for the full box or in a sufficiently large cylinder around
the ray. This is done in, e.g., \texttt{COLT} (\citeproc{ref-COLT}{A.
Smith et al., 2015}) and \texttt{SKIRT} (\citeproc{ref-SKIRT9}{Camps \&
Baes, 2020}). These codes perform full radiative transfer calculations,
but for simpler integrals the extra machinery is not necessary. A
similar method using the full mesh is implemented in the private version
of \texttt{AREPO}. These codes do not have simple Python interfaces, and
the mesh construction can be expensive, making their integration in
workflows that do not require radiative transfer or the full mesh
cumbersome. On the same test case as in \autoref{fig:yt}, we compared to
\texttt{COLT} and \texttt{SKIRT} and found that \texttt{vortrace} is
between 6 and 12 times faster and uses between 5 and 18 times less
memory. More details are given in the documentation.

\section{Software design}\label{software-design}

The main philosophy behind \texttt{vortrace} is to give the exact
integral through a Voronoi mesh without sacrificing performance and ease
of use. The algorithm itself (described in the README file) is
inherently efficient and exact, and is implemented in a C++ backend. We
then implement a Python wrapper around this backend using
\texttt{pybind11} (\citeproc{ref-pybind11}{Jakob et al., 2017}). The
package is installable via \texttt{pip}.

The general workflow of using the package is to first provide the
interface with a set of mesh generating points, generating a point cloud
object. This object contains methods that allow the user to provide an
arbitrary set of start and end points of rays to be integrated along.
Common projections (e.g., a flat \(x\)-\(y\) grid) and plotting routines
are provided, though we expect in many cases the user will want to fine
tune the projections or plots to their needs or taste.

\texttt{vortrace} attempts to strike a balance between being useful in a
wide variety of use cases without being overly sprawling and
complicated. For example, we used the kD-tree package \texttt{nanoflann}
(\citeproc{ref-blanco2014nanoflann}{Blanco \& Rai, 2014}) in lieu of
implementing our own. We have also provided some minimal utilities for
common projections, e.g.~along coordinate axes, and simple plotting
routines (\texttt{vortrace.plot}). However, we leave more complicated
operations like movie making to the user.

\section{Minimal example}\label{minimal-example}

This example assumes standard \texttt{Gadget}/\texttt{AREPO} units of
kpc for length and \(10^{10}\,M_{\odot}\) for mass. A more thorough
demonstration of the capabilities of \texttt{vortrace} is given in the
documentation.

\begin{verbatim}
# assuming pos and rho have been defined elsewhere
# pos is a (N,3) numpy array
# rho is a (N,) numpy array
BoxSize = 100
center = np.array([BoxSize]*3)/2.

# define image grid. e.g., want to make a 20 kpc x 20 kpc image
L = 20
extent = [center[0]-L/2., center[0]+L/2., center[1]-L/2., center[1]+L/2.]

# integrate through the full box along the z-axis with resolution 256^2
bounds = [0, BoxSize]
npix = 256

# now we make the projection. proj_xy is a (npix, npix) numpy array
import vortrace as vt
pc = vt.ProjectionCloud(pos, rho)
proj_xy = pc.grid_projection(extent, npix, bounds)
\end{verbatim}

\section{Research impact statement}\label{research-impact-statement}

\texttt{vortrace} has been used in a number of publications for
generating images and videos of galaxies (\citeproc{ref-Beane25a}{Beane,
2025}; \citeproc{ref-Beane25b}{Beane et al., 2025};
\citeproc{ref-Lucchini26}{Lucchini, Abramson, et al., 2026};
\citeproc{ref-Lucchini26b}{Lucchini, Connor, et al., 2026};
\citeproc{ref-Ortame26}{Ortame et al., 2026}; \citeproc{ref-Smith21}{M.
C. Smith, 2021}, \citeproc{ref-Smith2026}{2026};
\citeproc{ref-Smith21b}{M. C. Smith et al., 2021};
\citeproc{ref-Smith24a}{M. C. Smith, Fielding, Bryan, Kim, et al.,
2024}; \citeproc{ref-Smith24b}{M. C. Smith, Fielding, Bryan, Bennett, et
al., 2024}; \citeproc{ref-Sullivan2026}{Sullivan et al., 2026}).
Furthermore, the algorithm developed by Konietzka et al.
(\citeproc{ref-Konietzka25}{2025}) to compute electron dispersion
measures for fast radio bursts is closely related to vortrace,
demonstrating the broad utility of this type of approach.

\section{AI usage disclosure}\label{ai-usage-disclosure}

The initial version of the code did not use generative AI tools. Later
development has used Anthropic's Claude Code for refactoring, fixing
bugs, writing documentation, and adding some new convenience features
like support for periodic boundary conditions. All commits authored by
Claude Code are indicated in the commit itself, a standard testing
framework is used with continuous integration through GitHub actions,
and all changes were submitted as pull requests and vetted by the first
author. This manuscript was written by the authors with suggestions made
by Claude.

\section{Acknowledgements}\label{acknowledgements}

We would like to thank Scott Lucchini for providing extensive feedback
and testing \texttt{vortrace} at various stages of development. We would
also like to thank Lars Hernquist, Ruediger Pakmor, Adrian Price-Whelan,
and Aaron Smith for helpful discussions.

\section*{References}\label{references}
\addcontentsline{toc}{section}{References}

\protect\phantomsection\label{refs}

\end{document}